# Dependence of characteristics of alloyed nanocrystalline Cu films on the choice of alloying metal (Zr, Ta, W)

J. Houska[*], M. Zhadko, R. Čerstvý, P. Zeman

*Department of Physics and NTIS - European Centre of Excellence, University of West Bohemia in Pilsen, Univerzitni 8, 301 00 Pilsen, Czech Republic*

[*]*corresponding author, email jhouska@fav.zcu.cz*

## Abstract

We systematically investigate atomic-scale structures and functional properties of thin films of nanocrystalline Cu alloyed with a small amount of Zr, Ta or W. We focus on how the choice of the alloying metal affects the relationships between its content, location of its atoms, size of Cu grains, hardness and electrical resistivity. We find that while different metals lead to different structures and differently effective grain refinement, the hardness-grain size relationship is universal for all of them. Lowering the average grain size by an order of magnitude, from 221 to 22 nm, allowed us to increase the hardness from 2.5 GPa to 4.2 GPa (independently of the alloying metal) at a cost of increasing the electrical resistivity by a factor of 5-17 (depending on the alloying metal). The presented results are of more fundamental nature than isolated results for a single alloying metal, and as such they are important for a design of Cu-based functional materials with controlled trade-off between hardness, other mechanical properties such as fatigue resistance, electrical and thermal conductivity, fabricability and cost.

## Keywords

Nanocrystalline Cu; Cu alloys; Grain refinement; Sputtering; Hardness; Conductivity

## 1. Introduction

Copper is one of the most technologically important metals: exceptionally electrically conductive (almost as much as Ag and much more than all other metals including Au) and in turn also thermally conductive, easy to work with due to its malleability, ductility and fatigue resistance, and at the same time much more abundant and cheaper than the other noble metals. However, some of the prospective applications of Cu are limited by its low hardness (resistance against plastic deformation) and low thermal stability in terms of coalescence of grains during annealing. The welcomed and unwelcomed characteristics of pure copper are not easy to separate from each other, as they both directly result from its electronic structure: 11 valence electrons sitting in molecular orbitals with a high projection on 10 valence d-orbitals (mostly representing the covalent part of the bonding) and 2 valence s-orbitals (mostly representing the metallic part of the bonding) of Cu atoms. On the one hand, as many as 11 electrons guarantee at least one s-electron per atom, dramatically strengthening the metallic part of the bonding and leading to electrical conductivity and electronic part of thermal conductivity well above those of earlier transition metals where such a guarantee does not exist. On the other hand, the fact that the d-shell is full or almost full even before any covalent pairing weakens the covalent part of the bonding and in turn also the interatomic bonding as a whole (opposite to metals with approximately half-filled d-shell such as tungsten), limiting the deformation resistance and facilitating diffusion at a given temperature.

That said, the mechanical properties are given not only by intrinsic characteristics such as strength of Cu-Cu bonds, but also by extrinsic characteristics such as size of Cu grains in poly- or nanocrystalline copper. Indeed, there are worldwide efforts to alter the functional properties of Cu by a small addition of another metal (up to few at.%; both in bulk materials and in thin films). The incorporation of the alloying metal in general and its segregation at grain boundaries [1] in particular constitutes a way how to (i) achieve the desired grain refinement in itself and (ii) preserve the small grain size up to as high operation temperatures as possible. Probably the most frequently used alloying metal is Zr [2-10], due to its limited solubility in Cu lattice and relatively easy to achieve grain boundary segregation, combined with unlimited solubility with Cu in the liquid state which facilitates some of the preparation techniques. Some features of the resulting nanocomposites are shared with their classical prototypes such as superhard TiN separated by a thin layer of $Si_3N_4$ [11] or ZrN separated by a thin layer of Cu or Cu grains [12], other features are different (in the present case the minor phase is characterized by larger bonding energy and represents a strong point rather than a potential breaking point). Note that the Cu-rich Cu-Zr nanocomposites are not to be confused with Cu-Zr metallic glasses characterized by comparable contents of both elements [13-15]. The research on Cu-Zr [2-10] is complemented by a research on other Cu-rich binary materials such as Cu-Ta [16-18], Cu-Nb [19-21], Cu-W [22-24], Cu-Y [25,26], Cu-Hf [27], Cu-Mo [28] or Cu-Sc [29].

The main knowledge gap results from the fact that the available papers usually deal with only one binary system, or in other words that data available for various Cu-based binary alloys have been reported using various preparation techniques, conditions and equipment. This makes the big picture blurred and complicates making transferable conclusions such as whether the choice of the alloying metal in itself changes the hardness-grain size relationship or whether this relationship is independent of that choice (and similarly for other functional properties). Thus, we systematically investigate characteristics of three series of Cu-based nanocrystalline films, Cu-Zr, Cu-Ta and Cu-W, sputter deposited under the same conditions in the same system. The subject follows our investigations of the alloying metal choice in other materials such as amorphous nitrides [30], while being orthogonal to our recent experimental investigations of Cu-Zr [10] and Cu-Ta [31] which in part dealt with the same phenomena but for a single alloying metal. The metal choice is not random but spans (i) different periodic table groups and in turn different elemental characteristics (IVB Zr, VB Ta, VIB W) as well as (ii) systems with negative (Cu-Zr), slightly positive (Cu-W) and large positive (Cu-Ta) mixing enthalpy [32,33], allowing one to compare scenarios based on qualitatively different or qualitatively similar but quantitatively different thermodynamics. We focus on the location of atoms of the alloying metal (in solid solutions, along grain boundaries or in nanoparticles), grain size, hardness and electrical conductivity. We support the experiments by ab-initio calculations (lattice parameters in the context of solid solution formation) and classical molecular dynamics (MD; cross-check of the driving force toward grain boundary segregation or particle formation of various metals, following the recent progress of film growth simulations from nm to tens of nm scale [34]).

## 2. Methods

All films were prepared by dc magnetron co-sputtering of a Cu target and an alloying metal target in Ar discharge. There were 8-10 different contents of each alloying metal, controlled by adjusting the sputtering power (including zero value for pure Cu) in small steps until we achieved approximately saturation hardness and other film characteristics at the alloying metal contents (given in at.% throughout the paper) [Zr] = 2.3%, [Ta] = 6.0% and [W] = 4.9%. The films were deposited on glass substrates at a target-to-substrate distance of 150 mm, without any substrate bias voltage and external substrate heating. The base pressure was $\leq 2 \times 10^{-4}$ Pa and the working pressure was 0.5 Pa. The film thickness as measured by Veeco Dektak 8 stylus profiler was around 7 μm at deposition rates around 1.2 $nm.s^{-1}$.

The elemental composition was measured by wavelength dispersive spectroscopy in a Hitachi Su-70 scanning electron microscope with a primary electron energy of 15 kV (for Cu-Zr and Cu-Ta) and 20 kV (for Cu-W). A thin (14 nm) layer of carbon was sputtered on the sample surface before the measurement. Elemental standards were used for the quantitative analysis.

The size of Cu grains was estimated using X-ray diffraction (XRD; PANalytical X’Pert PRO MPD diffractometer with a CuKα radiation), as a size of coherently diffracting regions calculated using the Scherrer equation from the full width at half maximum of the Cu(111) diffraction peak. The peak has been corrected for instrumental broadening by an NIST $LaB_6$ powder standard. The diffraction patterns themselves are not shown graphically.

The transmission electron microscopy (TEM), including fast Fourier transform (FFT) analysis at selected locations, was performed using a JEOL JEM-2200FS microscope operating at an accelerating voltage of 200 kV. Cross-section samples were prepared using the following combination: polished silicon, resin, thin film, resin, thin glass. The sample was thinned out by ion milling in JEOL Cryo Ion Slicer IB-09060CIS or (in the [Ta] = 5.0% case) by focused ion beam milling using a Tescan AMBER dual-beam microscope.

The film hardness was measured by indentation using a Fischerscope H100 microhardness tester equipped with a Vickers diamond tip. Minimum 20 indents were made on each film with a consistent load of 10 mN and the results were averaged. The indentation depth was well below 10% of the film thickness. The electrical resistivity of the films was measured by the standard four-point probe method. At least three measurements were taken at different locations on each film.

The lattice parameters of substitutional solid solutions were predicted by ab-initio calculations for 32-atom supercells of fcc Cu where Zr, Ta or W replaced 0, 1 or 2 Cu atoms. The dependence on the distribution of atoms has been captured by performing the latter calculations three times, with the two alloying metal atoms in the minimum, medium and maximum distance. The calculations were performed using the Quantum Espresso code [35,36], Vanderbilt ultrasoft pseudopotentials representing the atom cores and inner electron shells [37], valence electron wavefunction expanded using a plane-wave basis set with an energy cutoff of 30 Ry and a density cutoff of 360 Ry, generalized-gradient PBE functional [38] representing the exchange and correlation energy, and $8 \times 8 \times 8$ k-point sampling. The lattice parameters and energies were obtained by fitting the Birch equation of state on the energy-volume relationships.

The film growth simulations were performed using the LAMMPs code [39,40]. The template was 72 000 atoms (14 400 frozen at the bottom, 57 600 thermostated at $T_{\text{growth}} = 300$ K) of ≈1.6 nm thick and $\approx 22 \times 22$ nm large Cu (001). The interatomic interactions were represented by force fields fitted for Cu-Zr [41] (Finnis-Sinclair), Cu-Ta [42] (angular-dependent generalization of embedded atom method) and Cu-W [43] (classical embedded atom method). In each deposition step, 144 atoms arrived, sufficiently far from each other to start as isolated. Around ≈200 000 deposited atoms were needed to convincingly capture the information of interest. The length of each deposition step was 1.5 ps, given by 3000 MD steps with a length of 0.5 fs. The energy of arriving atoms was 1 eV and the temperature of the film atoms was not controlled. See our papers on metallic glasses [44,45] and Refs. therein for justification and examples of a successful use of this simulation protocol (except the larger presently used cell size) and especially force fields.

## 3. Results and discussion

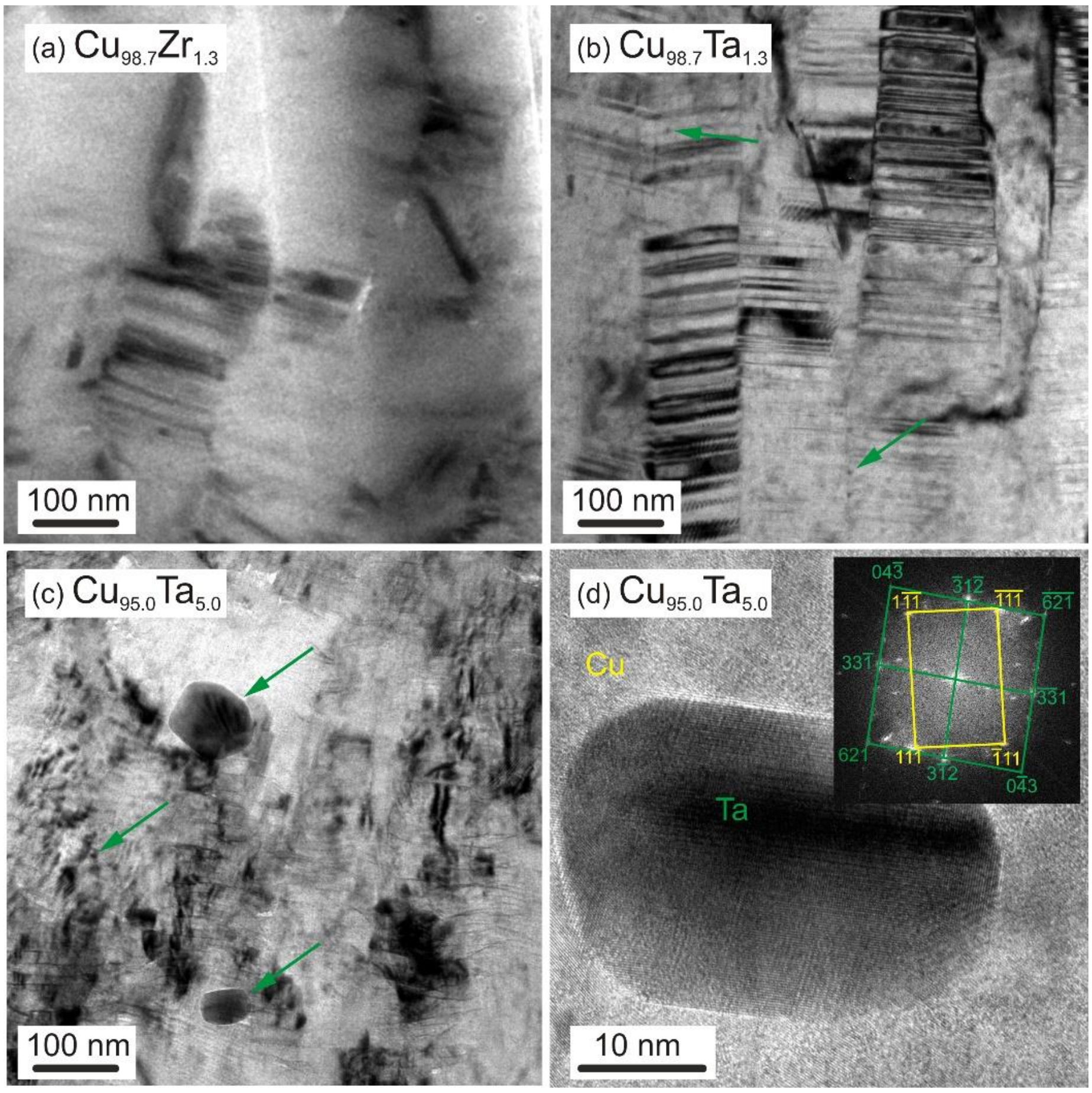

**Fig. 1**. Cross-section TEM images of the microstructures of sputtered Cu-Zr at [Zr] = 1.3% (a) and Cu-Ta at [Ta] = 1.3% (b) and 5.0% (c). There are no visible zones of segregated Zr in panel a (the various shades are due to various crystal orientations). There are small dark zones which may or may not constitute Ta nanoparticles in panel b, and larger dark zones which certainly constitute Ta nanoparticles in panel c (some of the zones are indicated by arrows in both cases). One of the nanoparticles observed at [Ta] = 5.0% is enlarged in panel d, including FFT analysis (demonstrating fcc Cu and tetragonal Ta structures) in the inset.

The film structures as examined by TEM are shown in Fig. 1 for the two extremal cases Cu-Zr and Cu-Ta (the lowest and the highest mixing enthalpy $H_{mix}$, respectively). Indeed, there is a qualitative difference. The structures of Cu-Zr do not contain any traces of Zr nanoparticles, neither at [Zr] = 1.3% (shown in Fig. 1a) nor at any higher [Zr] (not shown graphically). All Zr atoms are either inside Cu grains or at their boundaries, as discussed in more detail below in the context of their lattice parameters. On the contrary, the structures of Cu-Ta exhibit the presence of at least part of Ta atoms in nanoparticles rather than along boundaries of Cu grains. While at [Ta] = 1.3% (Fig. 1b) the corresponding dark zones are rather small and their interpretation is therefore to some extent ambiguous, at [Ta] = 5.0% (Fig. 1c) these dark zones are much larger and unambiguously represent crystalline Ta (which arguably supports this interpretation also at [Ta] = 1.3%). See also one of the Ta nanoparticles in larger scale in Fig. 1d, including the FFT analysis which reveals the expected fcc lattice of Cu around the nanoparticle and the tetragonal lattice of β-Ta (not to be confused with bcc α-Ta) inside the nanoparticle. This is the first fingerprint of differently effective grain refinement of Cu by its alloying by different metals, which are all almost insoluble in Cu but nevertheless exhibit very different driving forces toward grain boundary segregation.

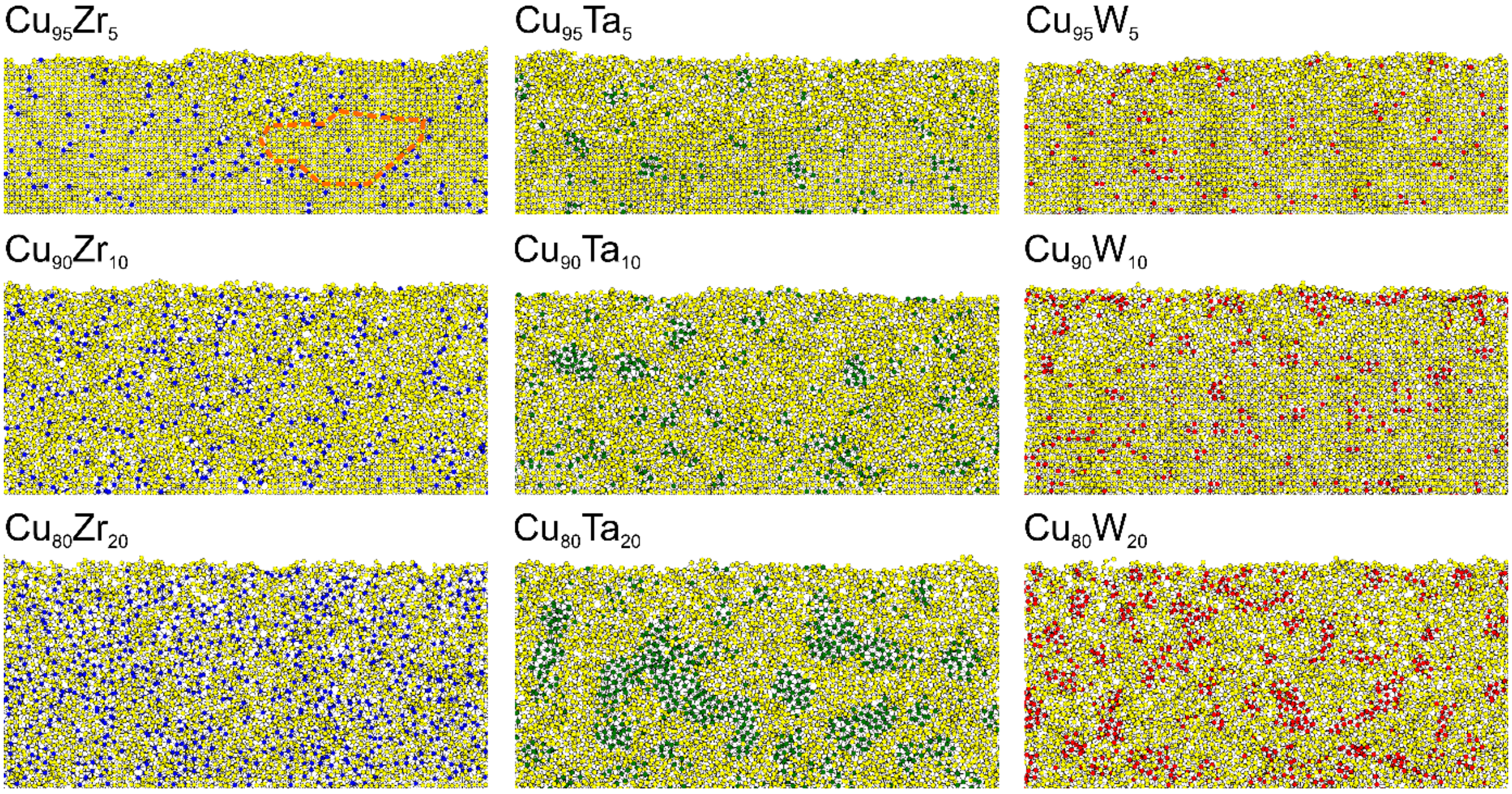

**Fig. 2**. Cutouts from top parts of snapshots from the end of MD simulations of the atom-by-atom growth of Cu-Zr (left, adapted from [34]), Cu-Ta (middle) and Cu-W (right) at 5%, 10% and 20% of the alloying metal. The Cu (001) template is not shown. Yellow balls are Cu, blue balls are Zr, green balls are Ta and red balls are W. The orange line in the top left panel highlights an example of Cu nanocrystal with Zr-rich surface. The horizontal dimension of each cutout is 15 nm (not to be confused with the larger horizontal dimension of the simulation cell).

The differences between driving forces which control the structural formation of Cu-Zr, Cu-Ta and Cu-W films during their atom-by-atom growth are cross-checked in Fig. 2 by snapshots from the corresponding growth simulations. The figure shows only those top parts of those snapshots which are necessary for the present discussion. In particular, enhanced alloying metal contents up to 20% reveal the phenomena of interest despite the computational costs affecting the time scale (which safely captures the dissipation of energy of arriving atoms, but not necessarily all diffusion and crystallization at $T_{growth}$) and the length scale (larger than that used to model the growth of monocrystals or glasses, but still smaller than grains in pure Cu). At [Zr] = 5%, the MD simulations confirm the desired Zr-enrichment of the surface of Cu-based grains, without any formation of Zr nanoparticles. However, the concentration of Zr inside many grains at [Zr] = 5% is still obviously higher than the very low equilibrium Zr solubility in Cu of 0.12 % [46] (negative $H_{mix}$ favors mixing in general, making the Cu-Zr system glass-forming and intermetallic-forming, not mixing in fcc lattice). This indicates metastable solid solution formation, discussed below. Higher [Zr] leads to a transition from nanocomposite to glassy structure, also well reproduced by this kind of simulations [44] and still without any Zr nanoparticles. On the contrary, the positive sign of $H_{mix}$ of Cu-Ta and Cu-W (consistent with smaller differences in terms of work function and electronegativity compared to the difference between Cu and Zr [47]) lead to qualitatively different behavior: the segregation of zones of alloying metal rather than grain boundary segregation is observable not only in the experiment (Fig. 1b-d) but also in simulations. Increasing [Ta] or [W] does not lead to any qualitative change, only to increasing size of the corresponding zones (once again similarly to the experiment). It is worth to remark that the same methodology and force field [43] successfully reproduced the present growth of heterogeneous Cu-W as well as the recently reported [45] growth of homogeneous Cu-Zr-W ($H_{mix}$ is positive for Cu-W but negative for Zr-W [32,33]).

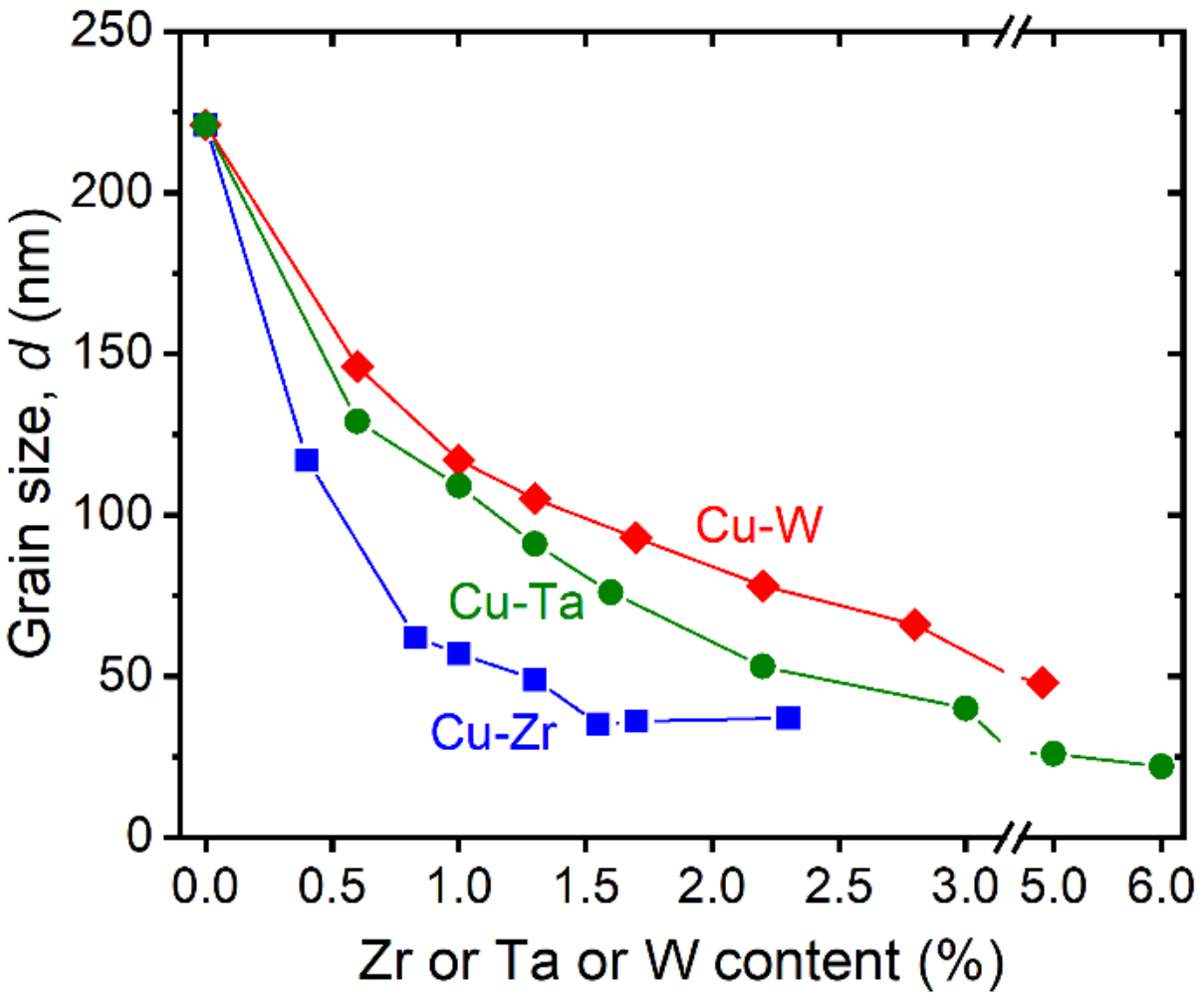

**Fig. 3**. Compositional dependence of the size of Cu-based crystals (coherently scattering domain size from XRD) in sputtered Cu-Zr (squares), Cu-Ta (circles) and Cu-W (diamonds).

The different effectiveness of different alloying metals in grain refinement, qualitatively predicted by the structural analysis above, is quantified in Fig. 3 in terms of average grain size ($d$). On the one hand, the figure confirms that the refinement as such took place in all cases, e.g. from $d$ = 221 nm (pure Cu) to 22 nm at [Ta] = 6.0 %. On the other hand, the refinement resulting from grain boundary segregation in Cu-Zr (steep $d$([Zr]) dependence) is much more significant than that resulting from nanoparticle formation in Cu-Ta and Cu-W (shallower $d$([Ta/W]) dependencies). To put one quantitative example, 1% of alloying metals leads to $d$ = 57 nm for Zr, 109 nm for Ta and 117 nm for W. Note that the grain refinement in Cu-W (smaller W zones in Fig. 2) is even less effective than that in Cu-Ta (larger Ta zones in Fig. 2). In other words, the effectiveness of the grain refinement is not completely correlated with mixing enthalpy. Once the qualitative transition from grain boundary segregation (preferred bonding of the alloying metals with Cu due to negative $H_{mix}$) to nanoparticle formation (the opposite due to positive $H_{mix}$) takes place, further increase in $H_{mix}$ does not further harm the grain refinement. The most noticeable correlation is monotonically decreasing effectiveness of grain refinement with increasing strength of bonds between atoms of the alloying metal (as indicated by melting temperatures of Zr, Ta and W of 1855, 3017 and 3422 °C, respectively). Experiments spanning more alloying metals may support these observations in the future.

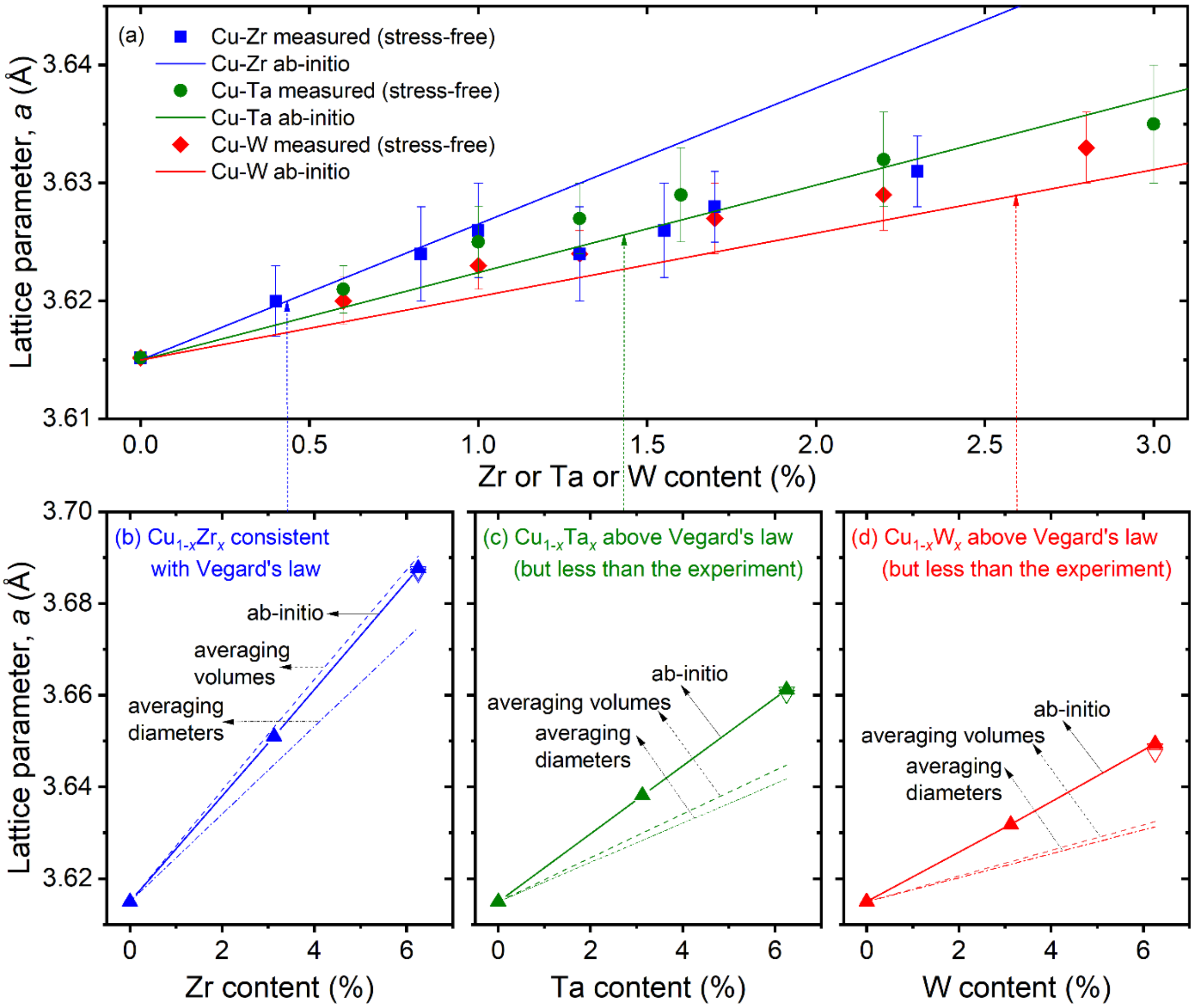

**Fig. 4**. Compositional dependence of the stress-free lattice parameter of Cu-based crystals in sputtered Cu-Zr (a, squares), Cu-Ta (a, circles) and Cu-W (a, diamonds). The measured values are compared with the prediction from ab-initio calculations (a, solid lines). Next, the prediction form ab-initio calculations is detailed for both Cu-Zr (b), Cu-Ta (c) and Cu-W (d), including ab-initio values corresponding to lowest-energy atomic distributions (full triangles and the same solid lines as in panel a) as well as other atomic distributions (empty triangles) and values obtained by averaging of atomic volumes (dashed lines) and atomic sizes (Vegard law; dashdotted lines).

The lattice parameter ($a$) of Cu-based grains at various contents of alloying metals is shown in Fig. 4. The figure compares stress-free $a_{exp}$ values measured for the actual grains (Fig. 4a) with $a_{calc}$ values obtained by ab-initio calculations for extremal cases in which all alloying atoms are in substitutional solid solutions (Figs. 4b-d; the trendlines are also copied in Fig. 4a).

The calculated data exhibit a negligible dependence on the distribution of alloying atoms in Cu lattice (full and empty triangles in Figs. 4b-d), and a very good agreement with the experiment: for pure Cu $a_{calc}$ = 3.631 Å compared to $a_{exp}$ = 3.615 Å (difference of only 0.4%). As the aim of the calculations is to capture the relative changes in $a$ resulting from alloying, the comparison of $a_{calc}$ with $a_{exp}$ is facilitated by visualizing $a_{calc}$ after rescaling by the factor 3.615/3.631. Furthermore, note the comparison of $a_{calc}$ with a prediction given by Vegard law (Figs. 4b-d), assuming atomic diameters of Cu, Zr, Ta and W of 2.556, 3.232, 2.859 and 2.741 Å, respectively. In the case of alloying Cu by Zr (low solubility in this particular lattice, but negative $H_{mix}$), the relative changes of $a_{calc}$ are in an excellent agreement with the corresponding weighted averages of atomic volumes (arguably more physics-based than averages of atomic diameters, given by the Vegard law as formulated for stable solid solutions of soluble isostructural salts, but leading a to worse agreement over here). In the case of alloying Cu by Ta or W (positive $H_{mix}$), the relative changes of $a_{calc}$ of the resulting metastable solid solutions are interestingly well above those given by any weighted average (but not above $a_{exp}$ - see next).

Figure 4 complements the above information about roles of different alloying metals. First, $a_{exp}$ of Cu-Zr is about equal to $a_{calc}$ up to [Zr] ≈ 1%, and it increases with increasing [Zr] - albeit with a smaller slope - also at higher [Zr] values. This indicates (consistently with the simulations in Fig. 2) that the Cu grains actually constitute solid solutions containing most of the first percent of Zr incorporated into the material, and part of the second and third percent. The difference between low equilibrium solubility and much higher effective solubility under non-equilibrium conditions is a known phenomenon (e.g. for Si in TiN, once again in the experiment [48] as well as MD simulations [49]) and has been actually reported also for Cu-Zr prepared by a similar [8] as well as different [50] technique. As the alloying by Zr leads to a very effective grain refinement already at the lowest [Zr] values below 1%, a case can be made that (i) the grain boundary segregation is a very effective pathway toward the refinement, taking into account that at most part of Zr atoms takes part in it, and, perhaps even more importantly, that (ii) the incorporation of Zr atoms inside the Cu grains slows down their growth as well.

That said, this kind of straightforward arguments cannot be formulated for Cu-Ta and Cu-W, because the dependencies of $a_{exp}$ on [Ta] and [W] in Fig. 4a are actually steeper than those of $a_{calc}$ (in other words, $a_{calc}$ explains only part of the difference between $a_{exp}$ and the Vegard law). First, the effective solubility of Ta and W in fcc Cu is actually expected to be lower than that of Zr (positive $H_{mix}$, lower equilibrium solubility and zones of pure Cu in Cu-Ta and Cu-W in Fig. 2 all indicate the same). Second, TEM in Fig. 1 directly confirms that at least a significant part of Ta is in Ta nanoparticles, not in solid solutions. Third, as $a_{exp}$ is not equal to but higher than $a_{calc}$, even a hypothetical formation of solid solutions containing all available Ta and W could explain only part of the $a_{exp}$ changes. Thus, the main conclusion to make is that substitutional Ta and W atoms, if there are any, do not constitute the most important kind of defects (in the broad sense of the word, regardless whether they are intentional or unintentional) in Cu grains. The replacement of Zr by Ta or W arguably increases the concentration of another kind of defects, e.g. due to bombardment by or even implantation of Ar, reflected from heavier Ta or W target atoms with higher energy than form lighter Zr atoms.

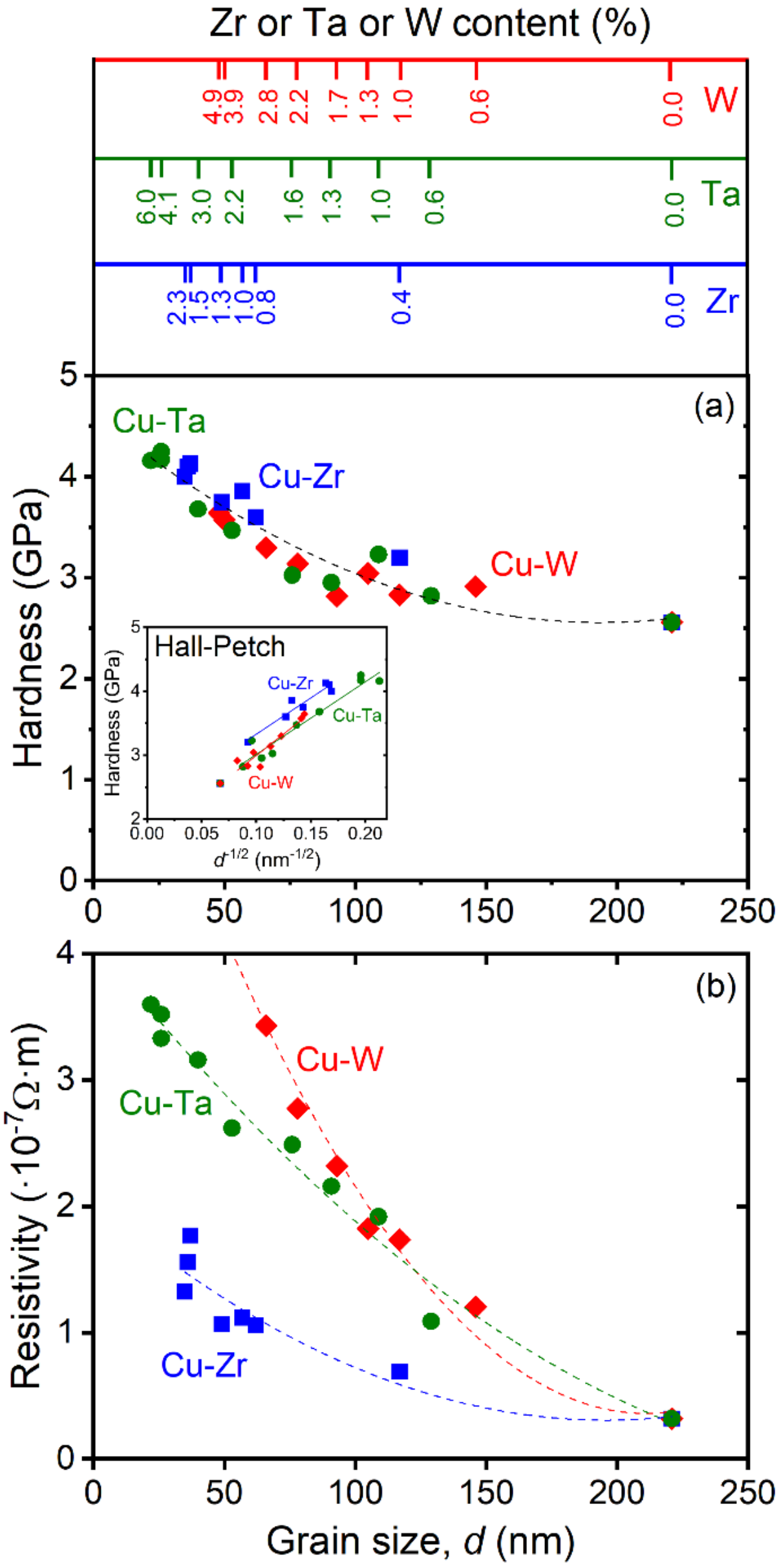

**Fig. 5**. Dependence of hardness (a) and electrical resistivity (b) of sputtered Cu-Zr (squares), Cu-Ta (circles) and Cu-W (diamonds) on the size of Cu-based crystals ($d$, bottom horizontal axis) and on the elemental composition (top horizontal axes). The inset in panel a shows the same hardness values as a function of $d^{-1/2}$ (Hall-Petch relationship) rather than $d$. The dashed lines are fits from quadratic regression, spanning all alloying metals in panel a, separately for each alloying metal in panel b. The solid lines in the inset are fits from linear regression, separately for each metal and not including pure Cu. See the text for equations of all fitted lines.

The most important functional properties resulting from the alloying of Cu and from the subsequent grain refinement are summarized in Fig. 5. The hardness ($H$, Fig. 5a) and electrical resistivity ($\rho$, Fig. 5b) are shown not only as a function of elemental composition (top axes), but especially as a function of the grain size (bottom axis). Indeed, it can be seen that while different alloying elements lead to different dependencies of both the hardness and the grain size on the alloying metal content, all of them follow the same dependence (dashed line in Fig. 5a) of hardness on the grain size: $H$ (GPa) = $4.6 - 0.021d(\text{nm}) + 5.5 \times 10^{-5}d(\text{nm})^2$ (at $r^2 = 0.90$ and with errors of the fitted coefficients on the order of the last digit shown). This quadratic fit is more universal, albeit at a cost of one more fitted parameter, than Hall-Petch relationships fitted for each alloying metal (not including pure Cu) in the inset: $H$ (GPa) = $2.19 + 11.3d(\text{nm})^{-1/2}$ for Cu-Zr, $1.87 + 11.4d(\text{nm})^{-1/2}$ for Cu-Ta and $1.65 + 13.4d(\text{nm})^{-1/2}$ for Cu-W.

Quantitatively speaking, the grain refinement spanning an order of magnitude, from $d = 221$ nm to $d = 22$ nm, allowed us to increase the hardness from 2.5 to 4.2 GPa, fulfilling the main technological motivation, and fulfilling it almost independently of the alloying metal used. That said, a detailed analysis reveals that $H$ of Cu-Zr is nevertheless slightly higher than that of Cu-Ta and Cu-W at the same grain size. While the Hall-Petch relationships for Cu-Ta and Cu-W reproduce also $H$ of pure Cu, that fitted for Cu-Zr is about 0.4 GPa above it. This indicates, consistently with the theoretical and experimental structural analysis, that the Zr incorporation is responsible not only for the crucial grain refinement (via grain boundary segregation as well as via slower growth of solid solution crystals) but also for a solid solution hardening.

While the dependence of $H$ on $d$ is almost independent of the alloying metal, Fig. 5b shows that the dependencies of $\rho$ on $d$ are different for different alloying metals: $\rho\ (10^{-7}\Omega\text{m}) = 2.0 - 0.018d(\text{nm}) + 4.5\times10^{-5}d(\text{nm})^2$ for Cu-Zr, $4.1 - 0.026d(\text{nm}) + 4.1\times10^{-5}d(\text{nm})^2$ for Cu-Ta and $6.9 - 0.062d(\text{nm}) + 1.5\times10^{-4}d(\text{nm})^2$ for Cu-W. Thus, the resistivity is not enhanced only by the scattering of conduction electrons at the grain boundaries. In parallel, the dependencies of $\rho$ on the content of alloying metal are also different for different alloying metals, and they do not correlate with their bulk resistivity (which is actually the highest for Zr and the lowest for W). However, at a given grain size $\rho$ increases with increasing content of the alloying metal, i.e. decreasingly effectiveness of the alloying metal in grain refinement (Fig. 3). The cost of grain refinement in terms of $\rho$ enhancement is (i) the lowest for effective grain refinement via a limited amount of W along grain boundaries and in solid solutions, (ii) higher for a medium amount of Ta in relatively small number of relatively large nanoparticles, and (iii) the highest for the relatively ineffective grain refinement via a high amount of W in many small nanoparticles. After substituting the minimum value $d = 22$ nm into the formulae above, we get $\rho = 1.7\times10^{-7}\ \Omega\text{m}$, $3.5\times10^{-7}\ \Omega\text{m}$ and $5.6\times10^{-7}\ \Omega\text{m}$ for Cu-Zr, Cu-Ta and Cu-W, respectively, compared to $0.32\times10^{-7}\ \Omega\text{m}$ for pure Cu. In other words, the aforementioned enhancement of $H$ from 2.5 to 4.2 GPa has been achieved at a cost of increasing $\rho$ by a factor of 5, 11 and 17 for Cu-Zr, Cu-Ta and Cu-W, respectively. The same can be expected for decreasing the electronic part of thermal conductivity, at a given temperature proportional to the electrical conductivity via the Wiedemann-Franz law.

## Conclusions

Atomic-scale structures and functional properties of thin films of nanocrystalline Cu alloyed with a small amount of Zr, Ta or W have been investigated by a combined approach of magnetron sputtering and atomic-scale simulations. Different properties of individual elements, at the first place different signs of their mixing enthalpy with Cu, lead to their different roles in structures formed: grain boundary segregation and solid solution formation in the case of Zr, formation of nanoparticles in the case of Ta and W. While the grain refinement as such has been achieved in all cases, the alloying metal content (and in turn the resistivity enhancement) leading to a given grain size is consequently different for different metals: the smallest for Zr, medium for Ta and the largest for W. However, the dependence of hardness on the grain size is almost the same for all alloying metals, independent of how the grain refinement has been achieved: $H \text{ (GPa)} = 4.6 - 0.021d(\text{nm}) + 5.5 \times 10^{-5}d(\text{nm})^2$. Lowering the grain size by an order of magnitude, from 221 to 22 nm, allowed us to increase the hardness from 2.5 GPa to 4.2 GPa at a cost of increasing the electrical resistivity by a factor of 5, 11 and 17 for Cu-Zr, Cu-Ta and Cu-W, respectively. The presented results are of more fundamental nature than isolated results for a single alloying metal, and as such they are important for a design of Cu-based functional materials with controlled trade-off between hardness, other mechanical properties such as fatigue resistance, electrical and thermal conductivity, fabricability and cost. Future research is recommended to be focused on (i) thermal stability of the grain refinement achieved and of the resulting properties, (ii) supporting some of the observations (such as negative correlation between grain refinement and melting temperature of alloying metals, or other than substitutional defects which surprisingly increase the lattice parameter in Cu-Ta and Cu-W) by a research in even wider range of alloying metals, and (iii) investigating the validity of the fitted dependencies such as $H(d)$ in a wider range of preparation conditions and techniques.

## Acknowledgment

This work was supported by the Czech Science Foundation under the project No. 23-07924I, and partially by the project QM4ST, funded as project No. CZ.02.01.01/00/22_008/0004572 by P JAC, call Excellent Research. The authors would like to thank Anna Benediktova for the TEM characterization.

## CRediT authorship contribution statement

**T. Houska**: Methodology, Investigation, Visualization, Writing – original draft. **M. Zhadko**: Conceptualization, Investigation, Visualization, Writing – review & editing. **R. Čerstvý**: Investigation. **P. Zeman**: Methodology, Writing – review & editing.

## Data availability

The data that support the findings of this article are openly available [51].